\RequirePackage[l2tabu,orthodox]{nag}
\documentclass
[11pt,letterpaper]
{article} 

\usepackage[notes=true,later=false,camera=false]{dtrt}
\usepackage[utf8]{inputenc}
\usepackage{etex}
\usepackage{thmtools}
\usepackage{ stmaryrd }
\usepackage{xspace,enumerate}
\usepackage[T1]{fontenc}
\usepackage[full]{textcomp}
\usepackage[american]{babel}
\usepackage{mathtools}
\usepackage{thmtools}
\usepackage{amsthm}

\usepackage{empheq}

\hypersetup{
colorlinks=true,
urlcolor=Cerulean,
linkcolor=RoyalBlue,
citecolor=OliveGreen,
linktocpage=true,
}
\renewcommand*\backref[1]{\ifx#1\relax \else (pg. #1) \fi}

\usepackage[capitalise,nameinlink]{cleveref}
\crefname{lemma}{Lemma}{Lemmas}
\crefname{fact}{Fact}{Facts}

\crefname{theorem}{Theorem}{Theorems}
\crefname{corollary}{Corollary}{Corollaries}
\crefname{claim}{Claim}{Claims}
\crefname{example}{Example}{Examples}
\crefname{algorithm}{Algorithm}{Algorithms}
\crefname{problem}{Problem}{Problems}
\crefname{definition}{Definition}{Definitions}
\crefname{equation}{Eq.}{Eq.}
\crefname{strategy}{Strategy}{Strategies}

\usepackage{paralist}
\usepackage{turnstile}
\usepackage[framemethod=TikZ]{mdframed}
\mdfsetup{frametitlealignment=\center}
\usepackage{tikz}
\usepackage{caption}
\DeclareCaptionType{Algorithm}
\usepackage{newfloat}
\usepackage{aliascnt}
\newtheorem{theorem}{Theorem}[section]
\newaliascnt{lemma}{theorem}
\newtheorem{lemma}[lemma]{Lemma}
\aliascntresetthe{lemma}\newtheorem*{lemma*}{Lemma}
\newaliascnt{remark}{theorem}

\aliascntresetthe{remark}\newtheorem*{remark*}{Remark}
\newaliascnt{definition}{theorem}
\newtheorem{definition}[definition]{Definition}
\aliascntresetthe{definition}\newtheorem*{definition*}{Definition}

\newtheorem{claim}[theorem]{Claim}
\newaliascnt{proposition}{theorem}
\newtheorem{proposition}[proposition]{Proposition}
\aliascntresetthe{proposition}
\newaliascnt{fact}{theorem}
\newtheorem{fact}[fact]{Fact}
\aliascntresetthe{fact}
\newaliascnt{corollary}{theorem}

\aliascntresetthe{corollary}

\newtheorem{algorithm-thm}[theorem]{Algorithm}

\usepackage[
letterpaper,
top=1.2in,
bottom=1.2in,
left=1in,
right=1in]{geometry}
\usepackage{newpxtext} 
\usepackage{textcomp} 
\usepackage{mathpazo}
\usepackage[scr=rsfso]{mathalfa}
\usepackage{bm} 
\let\mathbb\varmathbb
\usepackage{microtype}

\usepackage{footnotebackref}

\allowdisplaybreaks
\newcommand{\FormatAuthor}[3]{
\begin{tabular}{c}
#1 \\ {\small\texttt{#2}} \\ {\small #3}
\end{tabular}
}

\newcommand{\R}{{\mathbb R}}
\newcommand{\N}{{\mathbb N}}

\newcommand{\eps}{\varepsilon}

\newcommand{\E}{{\mathbb E}}

\newcommand{\tsii}[1]{\mathrm{T}_{\sigma_{#1}}}

\newcommand{\1}{\mathbf{1}}
\newcommand{\ip}[1]{\langle #1 \rangle}

\newcommand{\tr}{\mathrm{tr}}

\newcommand{\Var}{\mathrm{Var}}

\newcommand{\pE}{\tilde{\E}}

\newcommand{\cB}{\mathcal B}

\newcommand{\cS}{\mathcal S}

\newcommand{\poly}{\mathrm{poly}}

\newcommand{\mper}{\,.}
\newcommand{\mcom}{\,,}

\newcommand{\Norm}[1]{\left\lVert#1\right\rVert}

\newcommand{\cD}{\mathcal D}

\renewcommand{\emptyset}{\varnothing}
\renewcommand{\geq}{\geqslant}
\renewcommand{\leq}{\leqslant}
\renewcommand{\epsilon}{\varepsilon}

\usepackage{macros}
\title{Exponential Lower Bounds on Semidefinite Programming Relaxations for CSPs}
\author{
  \begin{tabular}{cc}
    \FormatAuthor{Pravesh K. Kothari}{kothari@cs.princeton.edu}{Princeton University} &
    \FormatAuthor{Andrew D. Lin}{andrewlin@princeton.edu}{Princeton University}
  \end{tabular}
}
  \date{\today}
\begin{document}

\newcommand{\sos}{\textsf{SOS}}
\newcommand{\SSS}{\mathbb{S}}
\maketitle
\newcommand{\tet}{\mathrm{T}_{\rho}}
\begin{abstract}
We prove that every semidefinite extended formulation that approximates Max 3-XOR to within a factor of $2-\epsilon$ requires $\exp(\tilde\Omega(n))$ size, improving the previous lower bound of $\exp(\log^2 n/\log\log n)$ \cite{LRS15}. More generally, our lower bound extends to approximating any constraint satisfaction problem to a factor better than a uniformly random assignment whenever the predicate supports a pairwise uniform probability distribution. Our results follow from improving the lower bound of \cite{LRS15} on the positive semidefinite rank of a matrix associated with a CSP instance.  

The proof was developed by trying to tinker with the argument of \cite{LRS15} with GPT-6 Astra Pro. We asked GPT to factorize the noisy $\tet Q$ factor in the positive semidefinite factorization of the pattern matrix and bound the separating functional in terms of the high-degree Fourier moments of the factor. All technical ideas in executing this plan are due to GPT Astra Pro. 
\end{abstract}
\newcommand{\iden}{\mathrm{Id}}
\newcommand{\trho}{\mathrm{T}_{\rho_0}}
\newcommand{\tri}[1]{\mathrm{T}_{\rho_{#1}}}
\newcommand{\trip}{\mathrm{T}_{\rho_{i+1}}}
\newcommand{\trilp}{\mathrm{T}_{\rho_{\ell+1}}}
\newcommand{\trpr}{\mathrm{T}_{\rho'}}
\newcommand{\tsi}{\mathrm{T}_{\sigma_i}}
\newcommand{\tsig}{\mathrm{T}_{\sigma}}
\newcommand{\ipf}[1]{\mathrm{I}^{(p)}[#1]}
\newcommand{\opt}{\mathsf{OPT}}
\newcommand{\imf}{\mathfrak{I}}
\newcommand{\mnf}{M_N^f}
\newcommand{\mcs}{M_{c,s}^{N,\Pi}}
\newcommand{\mcss}{M_{c,s}^{n,\Pi}}
\newcommand{\psr}{\mathsf{rk}_{\mathsf{psd}}}

\section{Introduction}
Semidefinite programming relaxations are one of the strongest algorithmic tools for designing approximation algorithms. Indeed, algorithms based on SDP relaxations have given us some of the most celebrated algorithmic breakthroughs, including the Goemans--Williamson algorithm for Max-Cut~\cite{GW95}, the Arora--Rao--Vazirani algorithm for uniform sparsest cut~\cite{ARV09}, robust learning of an arbitrary mixture of a fixed number of high-dimensional Gaussians~\cite{BDJKKV22}, and a host of other results in various areas of algorithm design. All these are instances of applications of a specific hierarchy of semidefinite programming relaxations called the sum-of-squares (SOS) hierarchy~\cite{Las01,Barak14}. Given its power, establishing strong lower bounds in the hierarchy has been a longstanding research direction, with prominent successes including nearly optimal lower bounds for refuting random constraint satisfaction problems (CSPs)~\cite{KMOW17}, lower bounds for certifying the clique number of random graphs~\cite{BHK16} and the optimum of the Sherrington--Kirkpatrick model~\cite{GJJPR20}, and beyond.

For Max 3-XOR, in particular, the lower bounds above show that even linear-degree sum-of-squares SDPs cannot beat the $1/2$-approximation guarantee of simply outputting a random truth assignment~\cite{Sch08}. The result generalizes to CSPs whose predicate supports a pairwise uniform distribution on its satisfying assignments~\cite[Corollary~1.3, see \Cref{fact:bck}]{BCK15} (a uniformly random Boolean predicate has this property with high probability as its arity grows~\cite{AH11}). For polynomial-size SOS relaxations, these CSP lower bounds confirm unconditionally what would follow for polynomial-bit relaxations admitting efficient optimization from the standard complexity conjecture that $\mathsf{NP}$ does not have polynomial-size circuits.\footnote{The NP-hardness follows from Austrin and Mossel's reduction~\cite{AM09} and OpenAI's Unique Games theorem~\cite{OAI26} (for Max 3-XOR, see H{\aa}stad~\cite{Has01}). Hardwiring a relaxation beating this threshold would give polynomial-size circuits for the gap problem.}

But, at the end of the day, these lower bounds are for a specific family of semidefinite programs. Could a \emph{different} family of semidefinite programs do better? In the context of linear programming, there are famous examples where exponential lower bounds on the number of inequalities in the original variables can be overcome with a polynomial-size linear program that cleverly introduces some additional variables (or, equivalently, writes the relevant polytope as a projection of a higher-dimensional polyhedron with polynomially many inequalities). For example, the regular $2^m$-gon needs $2^m$ inequalities in the plane but admits an LP with $O(m)$ inequalities~\cite{FRT12}. The standard SOS hierarchy on its vertices takes $2^{m-2}$ levels to recover the polygon, which has an exact SDP formulation of size $2m-1$~\cite{FSP17}. Could we unconditionally prove that no such SDP should help circumvent the SOS lower bounds above, in particular, for constraint satisfaction problems?

Formulating such a question without inadvertently subsuming the problem of separating $\mathsf{NP}$ from $\mathsf{P}/\mathsf{poly}$ requires some effort. This was done beautifully in a landmark work of Yannakakis~\cite{Yan88} when he introduced the model of \emph{extended formulations} as a model of general linear programs (LPs). At a high level, an extended formulation takes a linear optimization problem over a polytope (possibly of exponential facet complexity) and rewrites the polytope as a projection of a polyhedron with few inequalities in higher dimensions. This ``extension'' or ``lift'' to higher dimensions adds significant freedom and power, and showing lower bounds against this model has proven to be significantly challenging as a result. For a size-$r$ SDP relaxation, an affine slice of the $r\times r$ positive semidefinite cone projects onto a relaxation of the polytope~\cite{LRS15}. Yannakakis~\cite{Yan88} proved exponential lower bounds for symmetric LPs for the matching and traveling salesperson polytopes and left open whether polynomial-size LPs exist without the symmetry assumption.

For the traveling salesperson polytope, it took over two decades to remove the symmetry assumption in Yannakakis's LP lower bound. Fiorini et al.~\cite{FMPTW12} did so by making a remarkable new connection to one-way quantum communication, proving a $2^{\Omega(\sqrt n)}$ lower bound for $n$ cities. The area prospered, and new connections to geometry and communication complexity led to a sequence of breakthroughs, including Rothvo{\ss}'s $2^{\Omega(n)}$ lower bound for the perfect matching polytope~\cite{Rot14}, nearly exponential lower bounds for independent set polytopes~\cite{GJW16}, and tight bounds for LP approximations of the matching polytope~\cite{Sin18}. For Max 3-SAT, Chan, Lee, Raghavendra, and Steurer~\cite{CLRS13} used Sherali--Adams gaps to show that any LP beating $7/8$ by a fixed constant must have at least quasipolynomial size. Kothari, Meka, and Raghavendra~\cite{KMR17} then developed a new ``lifting theorem'' in communication complexity to strengthen this bound to $2^{n^{\Omega(1)}}$. In the stronger (and thus significantly harder) setting of SDPs, a breakthrough result of Lee, Raghavendra and Steurer~\cite[Theorems~1.5 and~1.6]{LRS15} gave a lower bound of $n^{\Omega(\log n/\log\log n)}$ for the same approximation guarantee by connecting SDP size to SOS degree, in analogy with the LP result of Chan et al. A KMR-like strengthening of the LRS bound to an exponential lower bound for SDP approximations of CSPs remained wide open despite efforts by several researchers.

In this work, we finally resolve this problem and prove that for every nonconstant Boolean predicate supporting a pairwise uniform distribution, beating a random assignment by any fixed constant requires an SDP of size $\exp(\tilde\Omega(n))$.
\begin{restatable}{theorem}{main}[Informal \Cref{thm:mainformal}]
\label{thm:main} 
    Let $P:\{0,1\}^k\to\{0,1\}$ be a predicate whose satisfying assignments support a pairwise uniform distribution, and write $\rho_P=2^{-k}|P^{-1}(1)|$. For every $0<\eps<(1-\rho_P)/2$, there exists a constant $\alpha=\alpha(P,\eps)>0$ such that the following holds for all sufficiently large $n$. Every SDP extended formulation of Max-$P$ of size less than $\exp(\alpha n/\log^2 n)$ assigns value greater than $1-\eps$ to some instance on $n$ variables in which no assignment satisfies more than a $\rho_P+\eps$ fraction of the constraints.
\end{restatable}
\newcommand{\timf}{\tilde{\imf}}
\newcommand{\tix}{\tilde{x}}
\newcommand{\pins}{\Pi_n^{\leq s}}
\newcommand{\pims}{\Pi_m^{\leq s}}

\subsection{Extended Formulations and Positive Semidefinite Rank}
In order to present our key new technical result, we introduce some of the basic machinery from ~\cite{LRS15}.
\begin{definition}
    An instance $\imf$ of a $k$-CSP Max-$\Pi_n$ consists of a predicate $P:\{0,1\}^k\rightarrow\{0,1\}$ and a collection of constraints, each on literals of distinct variables among $n$ Boolean variables $x_1, \cdots, x_n$. We write $\imf(x)$ for the fraction satisfied by $x$ and $\opt(\imf)=\max_x\imf(x)$.
\end{definition}
We begin by defining an SDP relaxation for a CSP, which is fixed for each $n$ and whose objective depends on the instance.
\begin{definition}
    Let $r,n\in \N$. A size-$r$ SDP relaxation of a CSP Max-$\Pi_n$ is defined as follows: First, associate every instance $\imf$ of Max-$\Pi_n$ with some matrix $\timf\in \R^{r\times r}$ and every assignment $x\in \{0,1\}^n$ with some matrix $\tix\in \R^{r\times r}$ such that for all $\imf,x$, we have $\imf(x)=\ip{\timf,\tix}$. Then, pick a linear map $A:\cS^r\rightarrow \R^q$ and a vector $b\in \R^q$ such that the spectrahedron $\cS_{A,b}\coloneqq\{y\in \R^{r\times r}|Ay=b,y\in \SSS^+_r\}$ contains $\tix$ for all $x\in \{0,1\}^n$. 
    
    For all instances $\imf$ of Max-$\Pi_n$, the SDP relaxation of $\imf$ is defined to be the optimization problem 
    $\cS_{A,b}(\imf)\coloneqq \sup_{y\in\cS_{A,b}}\ip{\timf,y}$. 
\end{definition}
\begin{definition}
    For $0\leq s\leq c\leq 1$, a sequence $\{\cS_n\}_{n=1}^\infty$ of SDP relaxations of Max-$\Pi$ achieves a \emph{$(c,s)$-approximation} to Max-$\Pi$ if for all $n\in N$, every instance $\imf$ of Max-$\Pi_n$ satisfying $\opt(\imf)\leq s$ satisfies $\cS_n(\imf)\leq c$.
\end{definition}
To show lower bounds on the size of a family of SDP relaxations achieving a $(c,s)$-approximation for Max-$\Pi$, we will show that a certain family of \emph{pattern matrices} generated by a function $f$ associated with $\Pi$ has large \emph{positive semidefinite rank}, which we define below.
\newcommand{\mn}{M_n^f}
\begin{definition}\label{def:mnf}
    Let $f:\{0,1\}^m\rightarrow [0,1]$ and $1\leq m\leq n$. The \emph{pattern matrix} $\mn$ is defined to be a matrix with entries indexed by ${[n]\choose m}\times \{0,1\}^n$ such that $\mn(S,x)=f(x_S)$ for all $S\in\binom{[n]}m$ and $x\in\{0,1\}^n$, reading the coordinates of $S$ in increasing order.
\end{definition}
\begin{definition}
    Let $M\in \R^{p\times q}_+$ be a matrix with non-negative entries. We define a \emph{rank-$r$ psd factorization} to be two collections $\{A_i:i\in [p]\},\{B_j:j\in [q]\}\subseteq \SSS^r_+$ of $r$-dimensional positive semidefinite matrices such that $M_{i,j}=\tr(A_iB_j)$ for all $i\in [p],j\in[q]$. Let the \emph{psd rank} $\psr(M)$ denote the smallest $r$ such that $M$ admits a rank-$r$ psd factorization.
\end{definition}
We define a sequence of matrices whose positive semidefinite rank is a lower bound on the size of approximating a Max-CSP $\Pi$.

\begin{definition}
    Given a CSP $\Pi$ and $0\leq s\leq c\leq 1$, let $\pins=\{\imf :\opt(\imf)\leq s\}$ denote the set of instances of $\Pi_n$ with value at most $s$. Define the sequence of matrices $\{\mcss\}_{n\geq 1}$ where $\mcss$ is a matrix with entries indexed by $\pins\times \{0,1\}^n$ such that $\mcss(\imf,x)\coloneqq c-\imf(x)$.
\end{definition}
\begin{fact}[Proposition~6.1 of \cite{LRS15}]\label{fact:psdrktosize}
    If there exists a sequence $\cS_n$ of SDP relaxations of size-$r_n$ achieving a $(c,s)$-approximation to Max-$\Pi_n$, then $\psr(\mcss)\leq r_n$ for all $n\in N$.
\end{fact}
We note that letting $f=c-\imf$ for $\imf\in\pims$ for any $m\leq n$, the pattern matrix $M_n^f$ is a submatrix of $\mcss$, and thus $\psr(\mcss)\geq \psr(M_n^f)$. 
\begin{definition}
    A \emph{degree-$d$ pseudodensity} is a function $D:\{0,1\}^m\rightarrow \R$ such that 
    \begin{enumerate}
        \item (Normalization) $\E_x D(x)=1$,
        \item (Positivity) $\E_x D(x)g(x)^2\geq 0$ for all polynomials $g:\{0,1\}^m\rightarrow \R$ with $\deg(g)\leq d/2$.
    \end{enumerate}
    The \emph{sum-of-squares degree} of a function $f:\{0,1\}^m\rightarrow \R$ is the smallest $d$ such that $\E_x D(x)f(x)\geq 0$ for all degree-$d$ pseudodensities $D$.
\end{definition}

Our main technical result proves a lower bound on the PSD rank of a pattern matrix $M^f_n$ as a function of the degree $d$ and the norm $\|D\|_{\infty}$ of a pseudo-density $D$, showing that $ \E_ D\tet f$ is \emph{not} non-negative. Intuitively, the latter condition means that sum-of-squares of degree $d$ fails to prove non-negativity of $\tet f$ (and therefore fails to prove non-negativity of $f$) while the former (the conclusion) ``lifts" this result to a lower bound against all semidefinite extended formulations via the connection to PSD rank. 

\begin{restatable}{theorem}{keytechnical}\label{thm:key-technical}
    Let $f:\{0,1\}^m\rightarrow [0,1]$ and $1\leq d\leq m$. If $\eps\in(0,1]$, $\rho\in(0,1)$, and a degree-$d$ pseudodensity $D$ satisfies $\E_x D(x)\tet f(x)<-\eps$, then for every $n\geq 2m$ and integer $2\leq p\leq\lceil d/4\rceil$, we have
    \begin{align*}
        \psr(M_n^f)\geq \left(\frac{nd\log(1/\rho)}{Cmp\log^2p}\right)^{p/2} \left(\frac{\eps}{2\Norm{D}_\infty \sqrt{\E_x f(x)}}\right)\mper
    \end{align*}
\end{restatable}
We note that the above theorem significantly strengthens the result of ~\cite{LRS15}, whose PSD rank lower bound for the same pattern matrix has a factor of $\Norm{D}_{\infty}^{-\Omega(d)}$, which can be as small as $2^{-\Omega(md)}$.

Our semidefinite extended formulation lower bounds can now be deduced: 
\begin{restatable}{theorem}{cspbound}\label{thm:cspbound}
    Let $\Pi$ be a $k$-CSP and fix a monotone increasing function $d:\N\rightarrow \N$ such that $d(n)\leq n$ for all $n$ and $d(n)\rightarrow\infty$. Fix $\eps>0$ and $0<s<c<1$. There exists a constant $K=K(\eps)$ depending only on $\eps$ such that the following holds:

    Suppose that at size $n$ the degree-$d=d(n)$ SOS relaxation cannot achieve a $(c+\eps,s)$-approximation for Max-$\Pi_n$. If $d(n)\geq 2k$, then for all $N\geq n$, any SDP relaxation achieving a $(c,s)$-approximation for Max-$\Pi_N$ must have size at least $2^{-Kn}\bigl(N/(kn\log^2d)\bigr)^{d/8}$.

\end{restatable}
\subsection{Proof Overview}
In this section, we give an overview of the proof of \Cref{thm:main}.

\parhead{The approach of \cite{LRS15} and limitations} Given a function $f:\{0,1\}^m\rightarrow \R$ such that degree-$d$ SOS does not recognize $f\geq 0$, one can show the matrix $\mn$ as defined in \Cref{def:mnf} does not admit a rank$\leq r$ psd factorization $\mn(S,x)=\tr(P(S)Q(x))$ by constructing a separating functional $L$ operating on ${n\choose m}\times 2^n$ matrices $M$ such that $L M\geq -\delta$ for every $M$ admitting a rank$-r$ psd factorization, and then showing that $L \mn <-\delta$. Specifically, they choose a degree-$d$ pseudodensity $D$ satisfying $\E_Df=\E_z D(z)f(z)<0$, and define the linear functional
\begin{align}\label{eq:separatingfunctional}
    L_D(M)\coloneqq \E_{|S|=m}\E_x D(x_S)M(S,x)\mcom
\end{align}
where the first expectation is over a uniformly random size-$m$ subset $S\subseteq[n]$ and the second is over a uniformly random $x\in \{0,1\}^n$. Note that $L_D(\mn)=\E_z D(z)f(z)< -\eps<0$ for some constant $\eps$. To show $L_D$ ``separates`` $\mn$ from the set of matrices admitting low-rank factorizations, we must show that $L_D(M)\geq-\eps$ for all such $M$, which can be done in two main steps. First, they show that if a matrix $M:{n\choose m}\times 2^n\rightarrow [0,1]$ has a psd factorization $M(S,x)=\tr(A(S)^2B(x)^2)$, then $L_D(M)$ can be lower bounded in terms of the degree $\deg(B)$, where $B$ is viewed as a polynomial in $\SSS^r_+[x_1, \cdots, x_n]$. Using a random restriction argument, they obtain a bound of
\begin{align*}
    L_D(M)\gtrsim -\deg(B)^{O(d)}\left(\frac{m}{n}\right)^{O(d)}\Norm{D}_\infty \sqrt{\E_f}\cdot \poly\left(\psr(M)\right)\mper
\end{align*}
Since $\deg(B)$ can be arbitrarily large for a factorization of $M=\mn$ even when the function $f$ has low degree, the second step is to show that $B(x)$ can be approximated by a low-degree matrix $\widetilde{B}(x)$, specifically one with $\deg(\widetilde{B})=\tilde \Theta(\Norm{D}_\infty)$ satisfying
\begin{align*}
    \left|\E_S\E_x D(x_S)\tr(A(S)^2\widetilde{B}(x)^2)- \E_S\E_x D(x_S)\tr(A(S)^2B(x)^2)\right|\leq O(\eps)\mper
\end{align*}
It now remains to choose $d$ such that there exists an instance $\imf$ of CSP $\Pi$ and a degree-$d$ pseudodensity satisfying $\E_D f<-\eps$ for $f=c-\imf$, as well as $n,m$ such that $L_D(M)\geq -\eps=-O(1)$ when $\psr(M)\leq r$, after which we can deduce $\psr(\mcss)\geq \psr(\mn)>r$ and thus a lower bound on the size of SDP relaxations of $\Pi_n$. By known SOS lower bounds \cite{BCK15}, for $d=O(m)$ there exists some $\imf$ and a degree-$d$ pseudodensity $D$ with $\E_z D(z)f(z)<0$. Since $D$ is an arbitrary degree-$d$ pseudodensity, $\Norm{D}_\infty$ can be as large as $2^m$, and thus using this as a lower bound on $\deg(\widetilde{B})$, the aforementioned bound becomes 
\begin{align*}
    L_D(M)\gtrsim -\Norm{D}_{\infty}^{\Omega(d)}\cdot m^{O(d)}\poly(\psr(M))/n^{O(d)}\geq- 2^{\Omega(md)}\cdot\poly(\psr(M))/n^{O(d)}\mper
\end{align*}
To ensure $L_D(M)\geq -\eps=-O(1)$, we must take $n\geq \max(2^{\Omega(m)}, r^{\Omega(1/d)})\geq \max(\Norm{D}_{\infty},r^{\Omega(1/d)})$, from which the best possible choice of parameters is $m=O(\log n)$, $d=O(m)$, and $r\leq \exp(O(md))=\exp(O(\log^2 n))$, producing a lower bound of $\psr(\mn)>\exp(\Omega(\log^2 n))$\footnote{We note that this is slightly stronger than the $\exp(\Omega(\log^2 n/\log\log n))$ lower bound stated by \cite{LRS15}; this is because they bound $\Norm{D}_\infty$ by a seemingly stronger $m^{O(d)}$ which in this regime only allows us to take $d=O(m/\log m)$.} on the size of SDP relaxations for Max-$\Pi$. The bottleneck to obtaining a stronger bound is the $\Norm{D}_{\infty}^{\Omega(d)}$ factor coming from the low-degree approximation to $B$, which can be as large as $2^{\Omega(md)}$. This, however, is unavoidable, as there exist degree-$\Omega(m)$ pseudodensities $D$ and matrices $B$ for which no degree $2^{O(m)}$ approximator is $O(1)$-close to the true value.

\newcommand{\mntf}{M_n^{\tet f}}
\parhead{Our approach} The key idea to our approach is to avoid the low-degree approximation altogether and consider the noisy $\tet Q$ in place of $Q$. For any $\rho\in (0,1)$, $\psr(\mntf)$ is a lower bound on $\psr(\mn)$: any rank-$r$ factorization $\mn(S,x)=\tr(P(S)Q(x))$ of $\mn$ immediately gives a rank-$r$ factorization $\mntf(S,x)=\tr(P(S)\tet Q(x))$ of $\mntf$. Furthermore, when $f$ is low-degree, a pseudodensity satisfying $\E_z D(z)f(z)<0$ must satisfy $\E_z D(z) \tet f(z)<0$ for $\rho$ sufficiently close to $1$, so $L_D(\mntf)<-\Omega(1)$ and we can work with $\mntf$ rather than $\mn$ itself. 

Given $M(S,x)=\tr(A(S)B(x))$, rather than bounding $L_D(M)$ by the degree of $B$ or $\tet B$, we instead consider some factorization $\tet B=GG^\top$ and
bound by $p$th Fourier moment $\ipf{G}=\sum_{\alpha\subseteq [n]}|\alpha|^p\Norm{\hat{G}(\alpha)}^2_F$, obtaining
\begin{align*}
    L_D(\tet M)\gtrsim -\left(\ipf{G}\right)^{1/2}\left(\frac{m}{nd}\right)^{p/2}\Norm{D}_\infty\poly(\psr(\tet M))\mper
\end{align*}
We now show that a factorization with small $\ipf{G}$ exists. While the high-degree Fourier moments of $\tet B$ are small for any $B$, this does not imply the Fourier moments of $(\tet B)^{1/2}$ are small, so a trivial factorization does not work. Instead, we note that for any matrix-valued $B'(x)$, we can construct $G'$ such that $G'(G')^\top= \tsig B'$ such that the Fourier moments of $G'$ are equal to those of $(B')^{1/2}$ by concatenating $(B')^{1/2}(x\oplus w)$ under every possible noise shift $w$ weighted by the square root of the probability that $\sigma$-correlated noise flips the coordinates in $w$. Our hope then is to find a decomposition $\tet B=B_0+\sum_{i}\tri{i} B^{(i)}$ where $\Norm{B_0}$ is small and the Fourier moments of $(B^{(i)})^{1/2}$ are sufficiently small, after which we can construct $G$ such that $\tet B=GG^\top$ by horizontally concatenating the factors of each summand. 
In light of this, first consider the decomposition
\begin{align*}
    \tsig B(x) =\E_{y\sim N_\sigma(x)}B(y) &=\left(\E_y B^{1/2}(y)\right)^2 + \Var_y(B^{1/2}(y))
    = (\tsig B^{1/2})^2 + \Var_y(B^{1/2}(y))\mper
\end{align*}
Note that for all $y$, $\Norm{B^{1/2}(y)}\leq \sqrt{\Norm{B(y)}}$, so $\Norm{(B^{1/2}-\frac12\sqrt{\Norm{B(y)}}\iden)(y)}\leq \frac12\sqrt{\Norm{B(y)}}$, and thus $\Norm{\Var_y(B^{1/2}(y))}\leq \max_y \Norm{(B^{1/2}-\frac12\sqrt{\Norm{B(y)}}\iden)(y)}^2 \leq \frac14\max_y\Norm{Q(y)}$. Therefore applying a noise operator to $B$ gives the square of the operator applied to matrix $B^{1/2}$, whose large Fourier moments must be small, as well as an error term with multiplicatively smaller norm. 

Letting $\rho=\sigma \rho'$ for some $\sigma,\rho'\in (0,1)$, we have $\tet B=\trpr\tsig B=\trpr (\tsig B^{1/2})^2+\trpr\Var_y(B^{1/2}(y))$, we let $\rho_1=\rho'$ and $B^{(1)}=(\tsig B^{1/2})^2$. We can then recursively apply the decomposition to $\trpr\Var_y(B^{1/2}(y))$, obtaining further values of $\rho_i,B^{(i)}$ and variance terms which decay exponentially in $i$. We can truncate at some $i$ and set $B_0$ to be the matrix square root of error term, which will have negligible Fourier mass, and thus we generate a finite-dimensional matrix $G$ such that $\tet B=GG^\top$ in this way. With careful choice of the noise decomposition at each recursive step, we obtain a bound of $\ipf{G}\leq (p^2/\log(1/\rho))^pr\max_y \Norm{Q(y)}$. Therefore, we obtain the following bound on the separating functional:
\begin{align*}
    L_D(\tet M)\gtrsim -\left(\frac{mp^2}{nd\log(1/\rho)}\right)^{p/2}\Norm{D}_\infty\poly(\psr( M))\mper
\end{align*}
To show this is $-O(1)$, we must have $n\gtrsim p^2m2^{2m/p}r^{\Omega(1/p)}/d\log(1/\rho)\gtrsim p^22^{2m/p}r^{\Omega(1/p)}/\log(1/\rho)$, where we use the bound $\Norm{D}_\infty\leq 2^m$. Thus we can choose parameters is $m,p,d=O(\sqrt n)$ and $r\leq \exp(O(p))=\exp(O(\sqrt n))$, and obtain an $\exp(\Omega(\sqrt{n}))$ lower bound on the size of SDP relaxations for Max-$\Pi$. A more involved decomposition and factorization can improve the $p^2$ dependence in the Fourier moment upper bound to $p\log^2p$ and therefore allows us to obtain an $\exp(\tilde\Omega(n))$ lower bound; we refer the reader to \Cref{sec:proofs} for more details.
\section{From SOS degree to SDP size}
In this section we prove \Cref{thm:main}, which we formally state below.
\begin{theorem}\label{thm:mainformal}
    Let $\Pi$ be a $k$-CSP with predicate $P:\{0,1\}^k\rightarrow \{0,1\}$ whose satisfying assignments support a pairwise uniform distribution, and write $\rho_P=2^{-k}|P^{-1}(1)|$. For every $\rho_P<s<c<1$, there exists a constant $\alpha=\alpha(P,s,c)>0$ such that for sufficiently large $n\in \N$ and every size-$r$ SDP relaxation $\cS$ of Max-$\Pi_n$ with $r<\exp(\alpha n/\log^2n)$, there exists a Max-$\Pi_n$ instance $\imf$ with $\opt(\imf)\leq s$ and $\cS(\imf)> c$.
\end{theorem}
Our proof makes use of the following lower bound on the sum-of-squares degree needed to approximate max-CSPs.
\begin{fact}[Corollary~1.3 of \cite{BCK15}]\label{fact:bck}
    For every $\eps > 0$ and $P:\{0,1\}^k\rightarrow \{0,1\}$ such that $P^{-1}(1)$ supports a pairwise uniform distribution, there exists $\delta > 0$ such that for all sufficiently large $n$, there is an instance $\imf$ of Max-$P$ on $n$ variables such that $\imf(x)\leq 2^{-k}|P^{-1}(1)|+\eps$ for all $x\in \{0,1\}^n$ while the value of the degree-$\delta n$ Max-$P$ SOS relaxation for $\imf$ is $1.$
\end{fact}
\begin{proof}[Proof of \Cref{thm:mainformal}]
Pick $\eps=\min(s-\rho_P,1-c)$. By \Cref{fact:bck}, there is a $\gamma\in(0,1)$ such that for every sufficiently large $m$ there is a Max-$P$ instance with optimum at most $s$ and degree-$d$ SOS value $1$, where $d=4\lfloor\gamma m/4\rfloor$. Let $K=K(\eps/2)$ be the constant from \Cref{thm:cspbound} and take $m=\lfloor a n/\log^2 n\rfloor$, where $a>0$ is small enough that $\log_2(1/(ka))\geq 16(K+1)/\gamma$. Since $\gamma m/2\leq d\leq m$, applying \Cref{thm:cspbound} with slack $\eps/2$ (so $c+\eps/2<1$) shows that any size-$r$ SDP relaxation achieving a $(c,s)$-approximation of Max-$\Pi_n$ must satisfy
\begin{align*}
    \log_2 r\geq -Km+\frac d8\log_2\!\left(\frac{n}{km\log^2d}\right)
    \ \geq\ -Km+\frac{\gamma m}{16}\log_2\!\left(\frac{1}{ka}\right)\ \geq\ m\mper
\end{align*}
Thus any relaxation of size $r<2^m$ gives value greater than $c$ on some instance of optimum at most $s$.
\end{proof}
\section{Proofs of \Cref{thm:key-technical,thm:cspbound}}\label{sec:proofs}
In this section, given a matrix-valued function $A:\cD\rightarrow \SSS^r$, we let $\Norm{A}\coloneqq \max_{x\in \cD}\Norm{A(x)}$ denote the maximum operator norm of a matrix in the image of $A$. We will also use the separating functional $L_D$ defined in \Cref{eq:separatingfunctional}.

We first prove \Cref{thm:key-technical}, which we restate below.
\keytechnical*
We present the proof given a few results. The first bounds the maximum operator norms of the factors in a psd factorization.
\begin{fact}[Corollary~6.8 of \cite{FGPRR15}]\label{fact:factorizationscaling}
    For every matrix $M\in\R^{X\times Y}_{\geq 0}$ and $r\geq \psr(M)$, there exist $P:X\rightarrow \SSS^r_+$ and $Q:Y\rightarrow \SSS^r_+$ such that $M(x,y)=\tr(P(x)Q(y))$ for all $x,y$ and $\Norm{P}\Norm{Q}\leq r\Norm{M}_\infty$.  
\end{fact}
Next, we define the $p$th Fourier moment for all $p>0$ and state two lemmas, the first showing we can factorize a smoothed matrix-valued function while having bounded Fourier moments, and the second showing a lower bound on the separating functional in terms of the Fourier moments of a factorization.
\begin{definition}
Let $f:\{0, 1\}^n\rightarrow \Omega$ and $\Norm{\cdot}_F$ be the Frobenius norm on $\Omega$. For any $p>0$, define the $p$-th Fourier moment of $f$ to be
    \begin{align*}
        \ipf{f}\coloneqq \sum_{\alpha\subseteq [n]}|\alpha|^p\Norm{\hat{f}(\alpha)}^2_F\mper
    \end{align*}
\end{definition}
\begin{lemma}\label{thm:factorize}
    Let $Q: \{0,1\}^n\rightarrow \SSS_+^r$. There is a constant $\kappa$ such that for every $\rho\in (0,1)$ and integer $p\geq 2$, there exists some $q\in \N$ and $B:\{0,1\}^n\rightarrow \R^{r\times q}$ such that $\tet Q = BB^\top$ and $\ipf{B}\leq r\Norm{Q}\left(\frac{\kappa p\log^2 p}{\log(1/\rho)}\right)^p$.
\end{lemma}
\newcommand{\hia}{H_{i,\alpha}}
\newcommand{\fia}{F_{i,\beta,H}}
\newcommand{\cia}{c_{i,\beta,H}}
\newcommand{\fii}{F^{(i)}}
\newcommand{\fig}{F_{i,\gamma}}
\newcommand{\fiig}[1]{F^{(i)}_{#1}}
\newcommand{\cig}{C_{i,\gamma}}

\begin{lemma}\label{thm:bound}
    Let $d\leq m\leq n$ and $p\leq\lceil d/4\rceil$ be positive integers, $D:\{0,1\}^m\rightarrow\R$ be a degree-$d$ pseudodensity, and $N':{[n]\choose m}\times \{0,1\}^n\rightarrow \R$ a matrix admitting a factorization $N'(S,x)=\tr(A^2_SB_xB_x^\top)$, where $A_S\in \SSS^r$ for all $S$ and $B_x\in \R^{r\times q}$ for all $x$. Then
    \begin{align*}
        L_D(N')\geq -2\Norm{D}_\infty\left(\frac{4m}{nd}\right)^{p/2}\left(\left(\max_S \Norm{A^2_S}\right)\cdot\ipf{B}\cdot \left(\E_x\E_S N'(S,x)\right)\right)^{1/2}\mper
    \end{align*}
    
\end{lemma}
We postpone the proof of \Cref{thm:factorize} to \Cref{sec:lems} and the proof of \Cref{thm:bound} to \Cref{sec:lemms}. We now prove \Cref{thm:key-technical}.
\begin{proof}[Proof of \Cref{thm:key-technical}]
    Let $r=\psr(M_n^f)$, and by \Cref{fact:factorizationscaling}, there exist $P:{[n]\choose m}\rightarrow \SSS^r_+$, $Q:\{0, 1\}^n\rightarrow \SSS^r_+$ such that $M_n^f(S,x)=\tr(P_SQ_x)$ and $\Norm{P}\Norm{Q}\leq r$. By \Cref{thm:factorize}, there exists $B:\{0, 1\}^n\rightarrow \R^{r\times q}$ such that $\tet Q=BB^\top$ and $\ipf{B}\leq r\Norm{Q}\left(\frac{\kappa p\log^2p}{\log(1/\rho)}\right)^p$. Letting
    \begin{align*}
        N'(S,x)\coloneqq \tr(P_S (\tet Q)(x))=\tet\tr(P_S Q_x)=\tet (M_n^f(S,x))=(\tet f)(x_S)\mcom
    \end{align*}
    we have $L_D(N')=\E_x\E_S D(x_S)N'(S,x)=\E_{S,x} D(x_S)(\tet f)(x_S)=\E_x D(x)\tet f(x)$ and $\E_x \E_S N'(S,x)=\E_x \tet f(x)=\E_x f(x)$, so by \Cref{thm:bound},
    \begin{align*}
        -\eps 
        &> \E_x D(x)\tet f(x)
        \\&=\E_x\E_S D(x_S)N'(S,x)
        \\&=L_D(N')
        \\&\geq -2\Norm{D}_\infty\left(\frac{4m}{nd}\right)^{p/2}\left(\left(\max_S \Norm{P_S}\right)\cdot\ipf{B}\cdot \left(\E_x\E_S N'(S,x)\right)\right)^{1/2}
        \\&\geq -2\Norm{D}_\infty\left(\frac{4m}{nd}\right)^{p/2}\left(\Norm{P}r\Norm{Q}\left(\frac{\kappa p\log^2p}{\log(1/\rho)}\right)^{p}\E f\right)^{1/2}
        \\&\geq -2\Norm{D}_\infty\left(\frac{4\kappa mp\log^2p}{nd\log(1/\rho)}\right)^{p/2}r\sqrt{\E f}\mper
    \end{align*}
    Rearranging gives the desired result.
    \end{proof}
Next, we prove \Cref{thm:cspbound}, which we restate below.
\cspbound*    
We use two simple results on the existence and properties of pseudodensities, which we prove in \Cref{sec:lems2}.
\begin{lemma}\label{lem:noisegap}
    Suppose that the degree-$d(n)$ SOS relaxation cannot achieve a $(c+\eps,s)$-approximation for Max-$\Pi_n$, where $\Pi_n$ is a $k$-CSP with $2k\leq d(n)$. Then for all $\rho\in[1-\eps/k,1]$ there exist an instance $\imf$ of Max-$\Pi_n$ and a degree-$d(n)$ pseudodensity $D$ such that $\opt(\imf)\leq s$ and $\E_x D(x)(c-\tet\imf(x))<-\eps/2$.
\end{lemma}
\begin{proposition}\label{fact:linfbound}
    A degree-$d$ pseudodensity $D$ on $m$ bits has a representative of norm at most $2^m$ that agrees with $D$ on all polynomials of degree at most $t=2\lfloor d/2\rfloor$.
\end{proposition}
We now complete the proof of \Cref{thm:cspbound}.
\begin{proof}[Proof of \Cref{thm:cspbound}]
    Write $d=d(n)$ and $B=N/(kn\log^2d)$, and let $C\geq 5$ be the constant from \Cref{thm:key-technical}. We may assume $0<\eps<1$, since degree-$d$ SOS has value at most $1$ when $d\geq 2k$. If $\eps B/C<1$, the claimed bound is at most $1$ for $K$ sufficiently large since $d\leq n$. Otherwise $N\geq 2n$. Set $\rho=1-\eps/k$. By \Cref{lem:noisegap} there is an instance $\imf$ with $\opt(\imf)\leq s$ and a degree-$d$ pseudodensity $D$ such that $f=c-\imf$ satisfies $\E_x D(x)\tet f(x)<-\eps/2$. Since $\tet f$ has degree at most $k\leq d/2$, \Cref{fact:linfbound} lets us choose $D$ with $\Norm{D}_\infty\leq 2^n$. Set $p=\lceil d/4\rceil$. Using $p\leq d/2$, $\log(1/\rho)\geq\eps/k$ and $0\leq f\leq 1$ in \Cref{thm:key-technical} gives
    \[
        \psr(\mnf)\geq \frac{\eps}{2^{n+2}}
        \left(\frac{Nd\log(1/\rho)}{Cnp\log^2p}\right)^{p/2}
        \geq \frac{\eps}{2^{n+2}}(\eps B/C)^{d/8}
        \geq 2^{-Kn} B^{d/8}
    \]
    for sufficiently large $K=K(\eps)$.
    Since $\mnf$ is a submatrix of the CSP slack matrix $\mcs$, the same lower bound holds for $\psr(\mcs)$ and hence for the size of any SDP relaxation achieving a $(c,s)$-approximation for Max-$\Pi_N$ by \Cref{fact:psdrktosize}.
\end{proof}

\subsection{Proof of \Cref{thm:factorize}}\label{sec:lems}
\newcommand{\bsl}{B_{S,\textsf{low}}}
\newcommand{\bsh}{B_{S,\textsf{high}}}
We prove \Cref{thm:factorize} given the following decomposition lemma.
\begin{lemma}\label{lem:decompose}
    There exists a constant $K$ such that for all $Q: \{\pm 1\}^n\rightarrow \SSS_+^r$, $\rho\in (0,1)$, and integer $p\geq 2$, there exists some $B':\{\pm 1\}^n\rightarrow\R^{r\times q}$ and $R_0, \cdots, R_t:\{\pm 1\}^n\rightarrow\SSS^r_+$ for $t\coloneqq \lceil\log_2 p\rceil$ satisfying the following properties:
    \begin{itemize}
        \item $\Norm{R_i}\leq \exp(-4\cdot 2^i)\Norm{Q}$ for all $1\leq i\leq t$ and $\Norm{R_0}\leq \frac14\Norm{Q}$, \label{item:normbound}
        \item $\ipf{B'}\leq r\Norm{Q}\left(\frac{Kp\log^2 p}{\log(1/\rho)}\right)^p$,
        \item $\tet Q=B'(B')^\top+\sum_{i=0}^t\tri{i}R_i$ where for all $0\leq i\leq t$, $\rho_i=\rho^{1-\theta_i}$ and $\theta_i=2^{i-t-1}$.
    \end{itemize}
\end{lemma}
\newcommand{\rdj}{\rho^d_j}
\begin{proof}[Proof of \Cref{thm:factorize}]
    Let $\ell=2p\log_2(n\log(1/\rho)/(Cp\log^2p))$. Apply the decomposition of \Cref{lem:decompose} on $Q,\rho,p$ to obtain $B', R_0, \rho_0, \cdots, R_t,\rho_t$ and recursively apply it on each of the $(R_i,\rho_i,p)$ to a total recursion depth of $\ell$. Let $\{B'_j\}_{j\in \Gamma}$ be the collection of all $B'$ factors with bounded Fourier moments from all applications of the decomposition, and $\{R_j\}_{j\in \Delta}$,$\{\rdj\}_{j\in \Delta}$ be the residual terms and noise values at depth-$\ell$ of our recursive decomposition.
    
    Let $B', R_0, \cdots, R_t, \rho_0, \cdots, \rho_t$ be the result of applying \Cref{lem:decompose} on some inputs $(M,\rho,p)$, and let $B'_0, \cdots, B'_t$ be the factors given by applying \Cref{lem:decompose} to the residuals $(R_i,\rho_i)$. We have
    \begin{align*}
        \sum_{i=0}^t\ipf{B'_i}
        &\leq
        r\sum_{i=0}^t\Norm{R_i}\left(\frac{Kp\log^2p}{(1-\theta_i)\log(1/\rho)}\right)^p
        \\&\leq r\Norm{M}\left(\frac{Kp\log^2p}{\log(1/\rho)}\right)^p\left(\frac{1}{4(1-\theta_0)^p}+\sum_{i=1}^t\frac{e^{-4\cdot 2^i}}{(1-\theta_i)^p}\right)
        \\&\leq \frac34r\Norm{M}\left(\frac{Kp\log^2p}{\log(1/\rho)}\right)^p=\frac34\mcom
    \end{align*}
    and $\sum_{i=0}^t \Norm{R_i}\leq \frac12\Norm{M}$,
    so by induction, the sum of $\ipf{B'}$ from the $\ell$-th level of our recursive decomposition will be at most $(3/4)^d r\Norm{Q}\left(\frac{Kp\log^2 p}{\log(1/\rho)}\right)^p$, and $\sum_{j\in \Delta}\Norm{R_j}\leq 2^{-\ell}\Norm{Q}$. 

    Now for all $j\in \Delta$, let $B^{(j)}\coloneqq (\mathrm{T}_{\rdj}R_j)^{1/2}$, so $\ipf{B^{(j)}}\leq n^p\E_x\tr(\mathrm{T}_{\rdj}R_j)\leq n^p\E_x\tr(R_j)\leq n^pr\Norm{R_i}$, and let $B\coloneqq \left[[B_j']_{j\in \Gamma}|[B^{(j)}]_{j\in \Delta}\right]$ be the horizontal concatenation of all $B'$ factors and the square roots of the depth-$\ell$ residuals. Then we have
    \begin{align*}
        \ipf{B}
        =\sum_{j\in \Gamma}\ipf{B'_j}+\sum_{j\in \Delta}\ipf{B^{(j)}}
        &\leq \sum_{i=0}^{\ell}\left(\frac34\right)^ir\Norm{Q}\left(\frac{Kp\log^2 p}{\log(1/\rho)}\right)^p + rn^p\sum_{j\in \Delta}\Norm{R_i}
        \\&\leq 5r\Norm{Q}\left(\frac{Kp\log^2 p}{\log(1/\rho)}\right)^p\mper
    \end{align*}        
\end{proof}

\begin{proof}[Proof of \Cref{lem:decompose}]
    For all $0\leq i\leq t$, write $\theta_i=2^{i-t-1}, \rho_i=\rho^{1-\theta_i}$, and $ \sigma_i=\rho^{\theta_i}$. Note that $\sigma_{t+1}=\rho$ and $\sigma_{i+1}=\sigma_i^2$ for all $i$, so $\tet Q = \tsii{t}\tsii{t-1}\cdots\tsii{1}\tsii{0}(\tsii{0}Q)$. We will construct sequences $Q_0, \cdots, Q_t$ and $R_0, \cdots, R_t$ such that $Q_0\coloneqq(\tsii{0}Q^{1/2})^2$, $Q_0+R_0=\tsii{0}Q$, and  $Q_{i}+R_i=\tsii{i-1}Q_{i-1}$ as follows. 

    Initialize $\cB_0=\{(\emptyset, \tsii{0}Q^{1/2})\}$. We define $Q_i$ and $R_i$ for all $1\leq i\leq t$ recursively as follows: for all $(\alpha, H)\in \cB_{i-1}$ and $\beta\subseteq [n]$, write
    \begin{align*}
        \fia(x)\coloneqq 
        \E_{y\sim N_{\sigma_{i-1}}(x)}\left[H(y)\prod_{j\in \beta}\frac{y_j-\sigma_{i-1} x_j}{\sqrt{1-\sigma_{i-1}^2}}\right]\mper
    \end{align*}
    
    Then, define the threshold $L_i=16\cdot 2^ii^2$ and the multiset $\cB_{i}\coloneqq \{\alpha\cup \beta, \fia:|\alpha\cup\beta|\leq L_i\}$, and write for all $\gamma\subseteq [n]$
        \newcommand{\rig}{R_{i,\gamma}}
\begin{align*}
    \fig\coloneqq \sum_{(\alpha,H)\in \cB_{i-1}} \sum_{\beta:\alpha\cup \beta=\gamma}\fia\fia^\top\mcom
\end{align*}
and define $Q_i=\sum_{|\gamma|\leq L_i}\fig$ and $R_i=\sum_{|\gamma|>L_i}\fig$. Notice that $Q_i+R_i=\tsii{i-1}Q_{i-1}$ for all $i$. Furthermore, since $\rho_i=\rho_{i-1}/\sigma_{i-1}$, we have
    \begin{align*}
        \tet Q=\tri{t}Q_t+\sum_{i=0}^t\tri{i}R_i\mper
    \end{align*}
    For any $\gamma\subseteq[n]$, let
    \begin{align*}
        \fiig{\gamma}(x)\coloneqq\E_{y\sim N_{\sigma_{i}}(x)}\left[Q^{1/2}(y)\prod_{j\in \gamma}\frac{y_j-\sigma_i x_j}{\sqrt{1-\sigma_i^2}}\right]\mper
    \end{align*}
    Note that the $\prod_{j\in \gamma}\frac{y_j-\sigma_i x_j}{\sqrt{1-\sigma_i^2}}$ are orthonormal.

    We state the following two claims which we will prove at the end of this section.
    \begin{claim}\label{claim:lambdaclaim}
        Let $\lambda_i=\frac{1}{1+\sigma_i}$. Then $\fia=\cia\fiig{\gamma}$, where
        $\cia=\begin{cases}
c_H \lambda_i^{|\alpha|/2}(1-\lambda_i)^{|\beta|/2},
& \alpha \cap \beta = \varnothing, \\
0, & \alpha \cap \beta \neq \varnothing.
\end{cases}
$
    \end{claim}
    
    Let $\cig\coloneqq\sum_{(\alpha,H)\in \cB_{i-1}}\sum_{\alpha\cup\beta=\gamma}\cia^2$.
\begin{claim}\label{claim:cigbound}
    $\cig\leq \exp(-4\cdot 2^i)$ for all $\gamma$ such that $|\gamma|>L_i$
\end{claim}
By \Cref{claim:lambdaclaim,claim:cigbound} and Parseval,
\begin{align*}
    R_i(x)=\sum_{|\gamma|> L_i}\cig\fiig{\gamma}(x) (\fiig{\gamma}(x))^\top
    &\preceq e^{-4\cdot 2^i}\sum_{\gamma\subseteq[n]}\fiig{\gamma}(x) (\fiig{\gamma}(x))^\top
    \\&=e^{-4\cdot 2^i}\sum_{\gamma\subseteq [n]}\left(\E_{y\sim N_{\sigma_{i}}(x)}\left[Q^{1/2}(y)\prod_{j\in \gamma}\frac{y_j-\sigma_i x_j}{\sqrt{1-\sigma_i^2}}\right]\right)^2
    \\&\preceq e^{-4\cdot 2^i} (\tsii{i} Q(x))\\&\preceq e^{-4\cdot 2^i}  \Norm{Q}\iden\mcom
\end{align*}
and therefore $\Norm{R_i}\leq  \exp(-4\cdot 2^i)\Norm{Q}$.

Define $G_{\gamma}\coloneqq\sqrt{C_{t,\gamma}}F^{(t)}_{\gamma}$ for all $|\gamma|\leq L_t$ and let $G\coloneqq[G_{\gamma}]_{|\gamma|\leq L_t}$ be the horizontal concatenation of all $G_{\gamma}$. Then $GG^\top=Q_t$. Now define $B'_{z}(x)=\left(\prod_{j=1}^n\frac{1+\rho_{t}z_j}{2}\right)^{1/2}G(x\odot z)$ and $B'\coloneqq[B'_{z}]_{z\in \{\pm 1\}^n}$ be the horizontal concatenation of the $B'_z$s, so $B'(B')^\top=\tri{t}Q_t$ and thus $\tet Q=B'(B')^\top+\sum_{i=0}^t\tri{i}R_i$.

It now remains to bound $\ipf{B'}$. Pick $\eta\coloneqq \sigma_t^{p/(p+L_t+1)}$ and $\nu\coloneqq\sigma_t/\eta$, and write
\begin{align*}
    G'_\gamma(x)\coloneqq \sqrt{C_{t,\gamma}}\left(\frac{1-\sigma_t^2}{1-\nu^2}\right)^{|\gamma|/2}\E_{y\sim N_\nu(x)}\left[Q^{1/2}(y)\prod_{j\in\gamma}\frac{y_j-\nu x_j}{\sqrt{1-\nu^2}}
\right]\mcom
\end{align*}
and $G'\coloneqq[G'_\gamma]_{|\gamma|\leq L_t}$ be the concatenation, so $G=\mathrm{T}_{\eta}G'$ and therefore we have 
\begin{align*}
    \ipf{B'}
    &=\sum_{\gamma:|\gamma|\leq L_t}\sum_{z\in \{\pm 1\}^n}\sum_{\alpha\subseteq [n]}|\alpha|^p
    \left(\prod_{j=1}^n\frac{1+\rho_{t}z_j}{2}\right)\Norm{\chi_\alpha(z)\widehat{G_\gamma}(\alpha)}_F^2
    \\&=\sum_{\gamma:|\gamma|\leq L_t}\sum_{\alpha\subseteq [n]}|\alpha|^p\eta^{2|\alpha|}\Norm{\widehat{G'_\gamma}(\alpha)}_F^2
    \\&\leq \sum_{\gamma:|\gamma|\leq L_t}\max_{a}a^p\eta^{2a}\E_x\tr(G'_\gamma(x)G'_\gamma(x)^\top)
    \\&\leq \left(\frac{p}{2e\log(1/\eta)}\right)^p\left(\frac{1-\sigma_t^2}{1-\nu^2}\right)^{L_t}\E_x\tr(\mathrm{T}_\nu Q(x))
    \\&\leq \left(\frac{p}{2e\log(1/\eta)}\right)^p\left(1+\frac{p}{L_t+1}\right)^{L_t}\E_x\tr(\mathrm{T}_\nu Q(x))
    \\&\leq \left(\frac{p}{2e\log(1/\eta)}\right)^pe^pr\Norm{Q}
    \\&\leq r\Norm{Q}\left(\frac{p+L_t+1}{\log(1/\rho)}\right)^p= r\Norm{Q}\left(\frac{O(1)\cdot p\log^2p}{\log(1/\rho)}\right)^p\mper
\end{align*}
\end{proof}
Finally, we prove \Cref{claim:lambdaclaim,claim:cigbound}.
\begin{proof}[Proof of \Cref{claim:lambdaclaim}]
    We will show by induction on $i$. Suppose that at step $i$, we have some $(\alpha,H)\in \cB_{i-1}$, where $H=c_HF^{(i-1)}_\alpha$, and $\beta\subseteq [n]$. Then we have
    \begin{align*}
        \fia(x)
        &=\E_{y\sim N_{\sigma_{i-1}}(x)}\left[c_H\E_{z\sim N_{\sigma_{i-1}(y)}}\left[Q^{1/2}(z)\prod_{j\in \alpha}\frac{z_j-\sigma_{i-1} y_j}{\sqrt{1-\sigma_{i-1}^2}}\right]\prod_{j\in \beta}\frac{y_j-\sigma_{i-1} x_j}{\sqrt{1-\sigma_{i-1}^2}}\right]
        \\&=c_H \E_{\substack{y\sim N_{\sigma_{i-1}}(x)\\ z\sim N_{\sigma_{i-1}}(y)}}
        \left[Q^{1/2}(z)\prod_{j\in\alpha}\frac{z_j-\sigma_{i-1}y_j}{\sqrt{1-\sigma_{i}}}\prod_{j\in\beta}\frac{y_j-\sigma_{i-1}x_j}{\sqrt{1-\sigma_{i}}}\right]\mper
    \end{align*}
   Note that independently for all $j$, we have $\E[y_j|x_j,z_j]=\sigma_{i-1}(x_j+z_j)/(1+\sigma_i)$. When $\alpha\cap\beta\neq \emptyset$, since $y_j^2=1$, we have
   $\E[(z_j-\sigma_{i-1}y_j)(y_j-\sigma_{i-1}x_j)|x,z]=(z_j+\sigma_ix_j)\E[y_j|x,z]-\sigma_{i-1}(1+x_jz_j)=0$.
Otherwise, we let $\gamma=\alpha\cup\beta$, and therefore for all $j\in \alpha, h\in \beta$, we have
    \begin{align*}
        \E\left[\frac{z_j-\sigma_{i-1}y_j}{\sqrt{1-\sigma_{i}}}\Big|x,z\right]=\frac{1}{\sqrt{1+\sigma_i}}\frac{z_j-\sigma_ix_j}{\sqrt{1-\sigma_i^2}}\mcom
    \end{align*}
    \begin{align*}
        \E\left[\frac{y_h-\sigma_{i-1}x_h}{\sqrt{1-\sigma_{i}}}\Big|x,z\right]=\frac{\sigma_{i-1}}{\sqrt{1+\sigma_i}}\frac{z_h-\sigma_ix_h}{\sqrt{1-\sigma_i^2}}\mper
    \end{align*}
    Thus when $\alpha\cap\beta=\emptyset$,
    \begin{align*}
        \fia(x)=c_H\frac{\sigma_{i-1}^{|\beta|}}{(1+\sigma_i)^{|\gamma|/2}}
        \E_{z\sim N_{\sigma_i}(x)}\left[Q^{1/2}(z)\prod_{j\in \gamma}\frac{z_j-\sigma_ix_j}{\sqrt{1-\sigma_i^2}}\right]
        =c_H\frac{\sigma_{i-1}^{|\beta|}}{(1+\sigma_i)^{|\gamma|/2}}
\fiig{\gamma}(x)\mper
    \end{align*}
    
    \end{proof}
\begin{proof}[Proof of \Cref{claim:cigbound}]
    Note that $\cig\leq 1$ for all $i$. Then since $\lambda_i\geq \frac12$,we have $L_{i-1}=(1-1/i)^2L_i/2\leq (1-1/i)|\gamma|\lambda_i$, so by \Cref{claim:lambdaclaim},
    \begin{align*}
        \cig
        = \sum_{\alpha\subseteq \gamma:|\alpha|\leq L_{i-1}}C_{i-1,\alpha}\lambda_{i}^{|\alpha|}(1-\lambda_{i})^{|\gamma|-|\alpha|}
        &\leq \sum_{\alpha\subseteq \gamma:|\alpha|\leq L_{i-1}}\lambda_{i}^{|\alpha|}(1-\lambda_{i})^{|\gamma|-|\alpha|}
        \\&=\Pr[\text{Bin}(|\gamma|,\lambda_i)\leq L_{i-1}]
        \\&\leq \exp(-4\cdot 2^i)\mper    \end{align*}
\end{proof}

\subsection{Proof of \Cref{thm:bound}}
\label{sec:lemms}
Before proving \Cref{thm:bound}, we define the following high-low degree decomposition of a matrix-valued function.
\begin{definition}
    Given $B:\{0, 1\}^n\rightarrow\R^{r\times q}$ and $d\leq n$, let $\chi_\alpha$ be the Fourier character for $\alpha\subseteq [n]$. For every $S\subseteq [n]$ with $\lvert S \rvert=m$, define the decomposition $B=\bsl+ \bsh$ such that $\bsh$ is the part of $B$ with degree $>d/2$ in the variables $S$:
\begin{align*}
 \bsh = \sum_{\substack{\alpha\subseteq [n]\\ \lvert  \alpha\cap S \rvert > d/2}} \hat B(\alpha) \chi_\alpha\mper
\end{align*}
\end{definition}
We have the following result from \cite{LRS15} lower bounding the separating functional. We note that \cite{LRS15} states it for symmetric $B$; however, the proof follows exactly the same when $B$ is rectangular.
\begin{fact}[Lemma~3.6 of \cite{LRS15}]
    Let $A:{[n]\choose m}\rightarrow \SSS^r$ and $B:\{0,1\}^n\rightarrow \R^{r\times q}$, and write $\tau \coloneqq \max_S \Norm{  A(S)^2}$. For any degree-$d$ pseudodensity $D:\{0,1\}^m\rightarrow\R$, we have
\label{fact:matrix1}
\begin{align*}
  \E_{S,x} D(x_S) \Norm{ A(S)B(x)}_F^2
  \ge - 2 \sqrt{\tau}\Norm{ D }_{\infty}
  \cdot \left(\E_{S,x}  \Norm{  \bsh(x) }_F^2\right)^{1/2} \cdot \left( \E_{S,x} \Norm{A(S) B(x)}_F^2 \right)^{1/2}\mper
\end{align*}
\end{fact}
Finally, we bound the expected squared Frobenius norm of $\bsh$ by the $p$-th Fourier moment for some $p$. This can be viewed as an analogue of \cite[Lemma~3.7]{LRS15}, which instead obtains an upper bound as a function of $\deg(B)$.
\begin{lemma}\label{lem:matrix2}
    Let $B:\{0, 1\}^n\rightarrow\R^{r\times q}$. For positive integers $d\leq m\leq n$ and $p\leq\lceil d/4\rceil$, we have
    \begin{align*}
        \E_{S,x}\Norm{\bsh}^2_F\leq \left(\frac{4m}{nd}\right)^p\ipf{B}\mper
    \end{align*}
\end{lemma}
\begin{proof}
    Put $h=\lfloor d/2\rfloor+1$. Since $h-p+1\geq d/4$, counting $p$-subsets of $\alpha\cap S$ gives
    \begin{align*}
        \Pr_S\left[|\alpha\cap S|>d/2 \right]
        \leq \frac{{|\alpha|\choose p}{n-p\choose m-p}}{{n\choose m}{h\choose p}}\leq \left(\frac{4m|\alpha|}{nd}\right)^p\mper
    \end{align*}
Therefore,
    \begin{align*}
    \E_S \E_x \Norm{  \bsh(x)}_F^2 
    = \sum_{\alpha\subseteq [n]} \Norm{  \hat B(\alpha) }_F^2 \cdot \Pr\left[|\alpha\cap S|>d/2 \right]
    &\leq \left(\frac{4m}{nd}\right)^p\sum_{\alpha\subseteq[n]}|\alpha|^p\Norm{  \hat B(\alpha) }_F^2 
    \\&\leq \left(\frac{4m}{nd}\right)^p\ipf{B}\mper
  \end{align*}

\end{proof}
\begin{proof}[Proof of \Cref{thm:bound}]
Using \Cref{fact:matrix1,lem:matrix2}, we have
    \begin{align*}
        L_D(N')
        &=\E_{S,x} \left[D(x_S)\tr(A_S^2 B_xB_x^\top)\right]
        \\&=\E_{S,x}\left[D(x_S)\Norm{A_S B_x}_F^2\right]
        \\&\geq -2\sqrt{\max_S \Norm{A_S^2}}\Norm{D}_\infty
\left(\E_{S,x}\Norm{\bsh(x)}_F^2\right)^{1/2}
\left(\E_{S,x}N'(S,x)\right)^{1/2}
\\&\geq-2\Norm{D}_\infty\left(\frac{4m}{nd}\right)^{p/2}\left(\left(\max_S \Norm{A^2_S}\right)\cdot\ipf{B}\cdot \left(\E_x\E_S N'(S,x)\right)\right)^{1/2}\mper
    \end{align*}
\end{proof}

\subsection{Proofs of \Cref{lem:noisegap,fact:linfbound}}
\label{sec:lems2}
\begin{proof}[Proof of \Cref{lem:noisegap}]
    Since the degree-$d(n)$ SOS relaxation cannot achieve a $(c+\eps,s)$-approximation, there exists an instance $\imf$ of Max-$\Pi_n$ such that $\opt(\imf)\leq s$ and a degree-$d(n)$ pseudodensity $D$ such that $\E_x D(x)(c-\imf(x))<-\eps$. Let $\rho\geq 1-\eps/k$ and write $\imf(x)=\frac{1}{M}\sum_{i=1}^MP_i(x)$, letting $C_1, \cdots, C_M$ be the clauses. Then we have 
    \begin{align*}
        |\tet \imf(x)-\imf(x)|\leq \frac1M\sum_{i=1}^M|\tet P_i(x)-P_i(x)|
        &\leq \frac1M\sum_{i=1}^M\E_{y\sim N_\rho(x)}|P_i(y)-P_i(x)|
        \\&\leq \frac1M\sum_{i=1}^M\E_{y\sim N_\rho(x)}\1\{y_{C_i}\neq x_{C_i}\}
        \leq \frac{k(1-\rho)}{2}\leq \frac\eps2\mper
    \end{align*}
    To take pseudoexpectations, apply the pointwise bound to each clause separately. On a scope $C_i$, each atom indicator $h_u(x)=\1\{x_{C_i}=u\}$ has degree at most $k$ and satisfies $h_u=h_u^2$ on the cube. Since $2k\leq d(n)$, its pseudoexpectation is nonnegative. These pseudoexpectations sum to $1$, so they give a probability distribution on the scope. Both $P_i$ and $\tet P_i$ depend only on this scope, where $|P_i-\tet P_i|\leq\eps/2$. Thus $\pE[P_i-\tet P_i]\leq\eps/2$ for each $i$. Averaging gives $\pE[c-\tet\imf]<-\eps+\eps/2=-\eps/2$.
\end{proof}
\begin{proof}[Proof of \Cref{fact:linfbound}]
    Truncate the Fourier expansion of $D$ at degree $t$. This preserves the pseudoexpectation of every polynomial of degree at most $t$, including every square tested at degree $d$. For $|\alpha|\leq t$, partition $\alpha=\beta\sqcup \gamma$ with $|\beta|,|\gamma|\leq d/2$. Cauchy--Schwarz for the pseudoexpectation gives $|\widehat D(\alpha)|=|\pE[\chi_\beta\chi_\gamma]|\leq(\pE[\chi_\beta^2]\pE[\chi_\gamma^2])^{1/2}=1$. Summing over at most $2^m$ coefficients bounds the norm of the truncation.
\end{proof}

\section*{Acknowledgements  and AI Methodology}
This project began in Fall 2025 with the goal of finding a new proof of sum-of-squares \emph{size} lower bounds in the ``$\pm 1$''-basis for Max 3-XOR and benefitted from many discussions with Avi Wigderson. The hope was that such a new proof would then generalize to other bases -- in which case, it would yield the extended formulation lower bounds proved in this paper. Our ideas for proving size lower bounds eventually got stuck but were rescued earlier this summer by an interaction with ChatGPT Pro. We were not able to generalize those ideas to give SDP extended formulation lower bounds but instead tinkering with the proof of Lee, Raghavendra, Steurer with AI models turned out to give the simple proof presented here. 

In the production of this paper, we have used AI models for the following tasks.
\begin{flushleft}
\begin{tabular}{lc}
\textbf{Activity} & \textbf{AI used} \\
Asking the research question & [No] \\
Coming up with the approach & [No] \\
Proof development & [Yes] \\
Writing and exposition & [No] \\
Checking for bugs & [Yes] \\
Other supporting tasks & [Yes] \\
\end{tabular}
\end{flushleft}

\parhead{Details.}
We started with the goal of tinkering with the approach of \cite{LRS15}. First, we asked Astra to improve the bounds of LRS, and it obtained an $\exp(\Omega(\log^2 n))$ lower bound by optimizing a step in their analysis. After failing to improve the bound further despite numerous tries, we used GPT to identify barriers to their approach. Subsequently, we provided ChatGPT 6-Astra with the idea to factorize the noisy matrix $\tet Q(x)$ in place of a low-degree approximation and to bound the separating functional in terms of high-degree Fourier moments of the factors, after which it was able to obtain, with minimal further mathematical input, an $\exp(\Omega(n^{1/3}))$ lower bound, which was later improved to $\exp(\Omega(\sqrt{n}))$ and then to $\exp(\Omega(n/\log^2 n))$. In particular, the construction of the factorization $\tet Q=BB^\top$ and technical details are entirely due to GPT-6 Astra. Finally, we digested and simplified the proof with help from GPT. 

We take full responsibility for the correctness and presentation of all results presented in this paper.

\bibliographystyle{alpha}
\bibliography{bib}

@inproceedings{Yan88,
  author = {Mihalis Yannakakis},
  title = {Expressing Combinatorial Optimization Problems by Linear Programs},
  booktitle = {Proceedings of the 20th Annual ACM Symposium on Theory of Computing},
  pages = {223--228},
  year = {1988},
  doi = {10.1145/62212.62232}
}

@misc{Barak14,
  author = {Boaz Barak},
  title = {Sparsest Cut and the {ARV} Algorithm},
  howpublished = {S3CS lecture notes, scribed by Tal Wagner},
  year = {2014},
  note = {\href{https://www.boazbarak.org/sos/prev/files/SOS-sparsest-cut.pdf}{Topic 6}}
}

@inproceedings{KMOW17,
  author = {Pravesh K. Kothari and Ryuhei Mori and Ryan O'Donnell and David Witmer},
  title = {Sum of Squares Lower Bounds for Refuting Any {CSP}},
  booktitle = {Proceedings of the 49th Annual ACM SIGACT Symposium on Theory of Computing},
  pages = {132--145},
  year = {2017},
  doi = {10.1145/3055399.3055485}
}

@inproceedings{BHK16,
  author = {Boaz Barak and Samuel B. Hopkins and Jonathan Kelner and Pravesh K. Kothari
            and Ankur Moitra and Aaron Potechin},
  title = {A Nearly Tight Sum-of-Squares Lower Bound for the Planted Clique Problem},
  booktitle = {57th Annual IEEE Symposium on Foundations of Computer Science},
  pages = {428--437},
  year = {2016},
  doi = {10.1109/FOCS.2016.53}
}

@inproceedings{GJJPR20,
  author = {Mrinalkanti Ghosh and Fernando Granha Jeronimo and Chris Jones
            and Aaron Potechin and Goutham Rajendran},
  title = {Sum-of-Squares Lower Bounds for {Sherrington--Kirkpatrick} via Planted Affine Planes},
  booktitle = {61st Annual IEEE Symposium on Foundations of Computer Science},
  pages = {954--965},
  year = {2020},
  doi = {10.1109/FOCS46700.2020.00093}
}

@article{FRT12,
  author = {Samuel Fiorini and Thomas Rothvo{\ss} and Hans Raj Tiwary},
  title = {Extended Formulations for Polygons},
  journal = {Discrete \& Computational Geometry},
  volume = {48},
  number = {3},
  pages = {658--668},
  year = {2012},
  doi = {10.1007/s00454-012-9421-9}
}

@article{FSP17,
  author = {Hamza Fawzi and James Saunderson and Pablo A. Parrilo},
  title = {Equivariant Semidefinite Lifts of Regular Polygons},
  journal = {Mathematics of Operations Research},
  volume = {42},
  number = {2},
  pages = {472--494},
  year = {2017},
  doi = {10.1287/moor.2016.0813}
}

@article{GW95,
  author = {Michel X. Goemans and David P. Williamson},
  title = {Improved Approximation Algorithms for Maximum Cut and Satisfiability Problems Using Semidefinite Programming},
  journal = {Journal of the ACM},
  volume = {42},
  number = {6},
  pages = {1115--1145},
  year = {1995},
  doi = {10.1145/227683.227684}
}

@article{ARV09,
  author = {Sanjeev Arora and Satish Rao and Umesh Vazirani},
  title = {Expander Flows, Geometric Embeddings and Graph Partitioning},
  journal = {Journal of the ACM},
  volume = {56},
  number = {2},
  pages = {5:1--5:37},
  year = {2009},
  doi = {10.1145/1502793.1502794}
}

@inproceedings{BDJKKV22,
  author = {Ainesh Bakshi and Ilias Diakonikolas and He Jia and Daniel M. Kane
            and Pravesh K. Kothari and Santosh S. Vempala},
  title = {Robustly Learning Mixtures of $k$ Arbitrary {Gaussians}},
  booktitle = {Proceedings of the 54th Annual ACM SIGACT Symposium on Theory of Computing},
  pages = {1234--1247},
  year = {2022},
  doi = {10.1145/3519935.3519953}
}

@inproceedings{Las01,
  author = {Jean B. Lasserre},
  title = {An Explicit Exact {SDP} Relaxation for Nonlinear 0-1 Programs},
  booktitle = {Integer Programming and Combinatorial Optimization},
  pages = {293--303},
  year = {2001},
  doi = {10.1007/3-540-45535-3_23}
}

@article{Has01,
  author = {Johan H{\aa}stad},
  title = {Some Optimal Inapproximability Results},
  journal = {Journal of the ACM},
  volume = {48},
  number = {4},
  pages = {798--859},
  year = {2001},
  doi = {10.1145/502090.502098}
}

@inproceedings{Sch08,
  author = {Grant Schoenebeck},
  title = {Linear Level Lasserre Lower Bounds for Certain $k$-{CSPs}},
  booktitle = {49th Annual IEEE Symposium on Foundations of Computer Science},
  pages = {593--602},
  year = {2008}
}

@article{AM09,
  author = {Per Austrin and Elchanan Mossel},
  title = {Approximation Resistant Predicates from Pairwise Independence},
  journal = {Computational Complexity},
  volume = {18},
  number = {2},
  pages = {249--271},
  year = {2009}
}

@article{AH11,
  author = {Per Austrin and Johan H{\aa}stad},
  title = {Randomly Supported Independence and Resistance},
  journal = {SIAM Journal on Computing},
  volume = {40},
  number = {1},
  pages = {1--27},
  year = {2011},
  doi = {10.1137/100783534}
}

@inproceedings{FMPTW12,
  author = {Samuel Fiorini and Serge Massar and Sebastian Pokutta and Hans Raj Tiwary and Ronald de Wolf},
  title = {Linear vs. Semidefinite Extended Formulations: Exponential Separation and Strong Lower Bounds},
  booktitle = {Proceedings of the 44th Annual ACM Symposium on Theory of Computing},
  pages = {95--106},
  year = {2012},
  doi = {10.1145/2213977.2213988}
}

@inproceedings{Rot14,
  author = {Thomas Rothvo{\ss}},
  title = {The Matching Polytope Has Exponential Extension Complexity},
  booktitle = {Proceedings of the 46th Annual ACM Symposium on Theory of Computing},
  pages = {263--272},
  year = {2014},
  doi = {10.1145/2591796.2591834}
}

@inproceedings{GJW16,
  author = {Mika G{\"o}{\"o}s and Rahul Jain and Thomas Watson},
  title = {Extension Complexity of Independent Set Polytopes},
  booktitle = {57th Annual IEEE Symposium on Foundations of Computer Science},
  pages = {565--572},
  year = {2016},
  doi = {10.1109/FOCS.2016.67}
}

@inproceedings{Sin18,
  author = {Makrand Sinha},
  title = {Lower Bounds for Approximating the Matching Polytope},
  booktitle = {Proceedings of the 29th Annual ACM-SIAM Symposium on Discrete Algorithms},
  pages = {1585--1604},
  year = {2018},
  doi = {10.1137/1.9781611975031.104}
}

@inproceedings{CLRS13,
  author = {Siu On Chan and James R. Lee and Prasad Raghavendra and David Steurer},
  title = {Approximate Constraint Satisfaction Requires Large {LP} Relaxations},
  booktitle = {54th Annual IEEE Symposium on Foundations of Computer Science},
  pages = {350--359},
  year = {2013},
  doi = {10.1109/FOCS.2013.45}
}

@inproceedings{BCK15,
  author = {Boaz Barak and Siu On Chan and Pravesh Kothari},
  title = {Sum of Squares Lower Bounds from Pairwise Independence},
  booktitle = {Proceedings of the 47th Annual ACM Symposium on Theory of Computing},
  pages = {97--106},
  year = {2015},
  doi = {10.1145/2746539.2746625}
}

@inproceedings{KMR17,
  author = {Pravesh K. Kothari and Raghu Meka and Prasad Raghavendra},
  title = {Approximating Rectangles by Juntas and Weakly-Exponential Lower Bounds for {LP} Relaxations of {CSPs}},
  booktitle = {Proceedings of the 49th Annual ACM SIGACT Symposium on Theory of Computing},
  pages = {590--603},
  year = {2017},
  doi = {10.1145/3055399.3055438}
}

@misc{OAI26,
  author = {{OpenAI}},
  title = {The {Unique Games} Theorem},
  year = {2026},
  howpublished = {Preprint, September 23},
  note = {\href{https://github.com/openai/math/tree/main/preprints/The-Unique-Games-Theorem-September-23-2026}{Manuscript and formalization}}
}

@inproceedings{LRS15,
author = {Lee, James R. and Raghavendra, Prasad and Steurer, David},
title = {Lower Bounds on the Size of Semidefinite Programming Relaxations},
year = {2015},
isbn = {9781450335362},
publisher = {Association for Computing Machinery},
address = {New York, NY, USA},
url = {https://doi.org/10.1145/2746539.2746599},
doi = {10.1145/2746539.2746599},
booktitle = {Proceedings of the Forty-Seventh Annual ACM Symposium on Theory of Computing},
pages = {567–576},
numpages = {10},
location = {Portland, Oregon, USA},
series = {STOC '15}
}

@article{FGPRR15,
  author  = {Fawzi, Hamza and Gouveia, Jo{\~a}o and Parrilo, Pablo A.
             and Robinson, Richard Z. and Thomas, Rekha R.},
  title   = {Positive semidefinite rank},
  journal = {Mathematical Programming},
  year    = {2015},
  volume  = {153},
  number  = {1},
  pages   = {133--177},
  doi     = {10.1007/s10107-015-0922-1}
}

\end{document}